\documentclass[11pt,letterpaper]{article}
\pdfoutput=1

\usepackage[linesnumbered,boxruled,vlined]{algorithm2e}

\usepackage[margin=1in]{geometry}
\usepackage[T1]{fontenc}
\usepackage{microtype}
\usepackage{setspace}   

\usepackage{amsmath}
\usepackage{amsthm}
\usepackage{mathtools}
\usepackage{newpxtext,newpxmath}
\allowdisplaybreaks[2]

\usepackage{graphicx}
\graphicspath{{./}{./figures/}}
\usepackage{booktabs}
\usepackage{threeparttable}
\usepackage[margin=15pt,font=small,labelfont={bf}]{caption}
\usepackage{subcaption}
\usepackage{enumitem}
\setlist{itemsep=2pt, topsep=4pt, parsep=0pt}
\setlist[enumerate]{label=(\arabic*)}
\usepackage{comment}
\usepackage{cite}
\usepackage{tikz}
\usetikzlibrary{arrows.meta,calc}
\usepackage{tikz-cd}

\usepackage[dvipsnames]{xcolor}
\colorlet{LinkBlue}{blue!60!black}
\colorlet{CiteGreen}{green!45!black}
\colorlet{UrlViolet}{violet}
\usepackage[unicode,pdfencoding=auto,colorlinks=true]{hyperref}
\hypersetup{linkcolor=LinkBlue, citecolor=CiteGreen, urlcolor=UrlViolet}
\usepackage{bookmark}
\usepackage{thm-restate}
\usepackage[capitalise,noabbrev,nameinlink]{cleveref}

\theoremstyle{plain}
\newtheorem{theorem}{Theorem}
\newtheorem{lemma}[theorem]{Lemma}
\newtheorem{corollary}[theorem]{Corollary}

\newtheorem{claim}[theorem]{Claim}

\newtheorem{observation}[theorem]{Observation}

\usepackage{tcolorbox}
\newtcolorbox{problemdef}{
    colback=white, colframe=black, boxrule=0.8pt,
    arc=0pt, outer arc=0pt,
    left=4pt, right=4pt, top=2pt, bottom=2pt,
    before skip=6pt, after skip=6pt
}

\newcommand{\eps}{\varepsilon}

\usepackage[whole]{bxcjkjatype}

\title{A PTAS for Square-Free 2-Matching}
\author{
Takashi Noguchi \\
Kyoto University\\
\texttt{tnoguchi@kurims.kyoto-u.ac.jp} \and
Tatsuya Terao \\
Kyoto University\\
\texttt{ttatsuya@kurims.kyoto-u.ac.jp}\\
\texttt{tatsuya.terao.99@gmail.com}
}

\date{}

\begin{document}

\maketitle

\begin{abstract}
    A $C_{\le 4}$-free (simple) $2$-matching is an edge set that has at most $2$ edges incident to each vertex and contains no cycle of length $3$ or $4$. For the problem of finding a maximum cardinality $C_{\le 4}$-free $2$-matching in a given graph, the complexity is still open. One of the main motivations for the problem is that even a PTAS for the problem implies improved approximation ratios for the $2$-edge-connected spanning subgraph problem ($2$-ECSS) and the $2$-vertex-connected spanning subgraph problem ($2$-VCSS).

    In this paper, we present a simple PTAS for the problem based on local search. For the triangle-free case, in which only cycles of length $3$ are forbidden, Bosch-Calvo, Grandoni, and Jabal Ameli [Math.\ Program., 2026] gave a PTAS based on local search, which exploits the existence of a short augmenting trail as in the maximum matching problem. In contrast, our PTAS exploits the fact that, as long as the current solution is not a $(1-\varepsilon)$-approximate solution, there exists an edge set of size $2^{O(1/\varepsilon)}$ whose symmetric difference with the current solution is a larger $C_{\le 4}$-free $2$-matching. Accordingly, our analysis is substantially different from theirs. Moreover, our analysis is simple.
\end{abstract}

\section{Introduction} \label{sec:intro}

Let $G = (V, E)$ be an undirected graph.
An edge set $M \subseteq E$ is a \emph{(simple) $2$-matching}\footnote{Since all $2$-matchings considered in the paper are simple, we omit the word ``simple'' for brevity.} if every vertex of $G$ is incident to at most two edges in $M$.
It is well known that a $2$-matching of maximum cardinality can be computed in polynomial time by a reduction to the matching problem.
However, the problem often becomes difficult when additional constraints are imposed on $M$.

A natural way to restrict $2$-matchings is to forbid short cycles.
For a positive integer $k$, a $2$-matching is said to be \emph{$C_{\le k}$-free} if it contains no cycle of length at most $k$.
The complexity of finding a $C_{\le k}$-free $2$-matching of maximum cardinality has been well studied.

If $k \ge |V|/2$, then a $C_{\le k}$-free $2$-matching with $|V|$ edges is a Hamilton cycle of $G$, and hence the problem contains the Hamilton cycle problem as a special case.
Papadimitriou showed that the problem is NP-hard for every $k \ge 5$ (as described by Cornu\'{e}jols and Pulleyblank~\cite{CP}).
For $k = 3$, the problem of finding a $C_{\le 3}$-free $2$-matching of maximum cardinality is called \textsc{triangle-free $2$-matching}, and it is known to be solvable in polynomial time~\cite{HartD, R-HartD, PalK}.
On the other hand, the complexity of the problem for $k = 4$ remains open.
In this paper, we focus on the case $k = 4$, which is formulated as follows.

\begin{problemdef}
    \textsc{$C_{\le 4}$-free 2-matching}

    \textbf{Input:}
    A simple graph $G = (V, E)$

    \textbf{Output:}
    A $C_{\le 4}$-free $2$-matching $M \subseteq E$ of maximum cardinality
\end{problemdef}


\paragraph{Motivation.}
Our motivation for studying \textsc{$C_{\le 4}$-free 2-matching} comes from its connection to approximation algorithms for $2$-connectivity network design problems.
Such a connection is well known for the case $k = 3$.
Indeed, \textsc{triangle-free $2$-matching} plays an important role in improving the approximation ratios for the $2$-edge-connected spanning subgraph problem ($2$-ECSS)~\cite{KN, BGGHJL25, HLL, Ameli} and the $2$-vertex-connected spanning subgraph problem ($2$-VCSS)~\cite{KN26, Ameli}.
In $2$-ECSS (resp.\ $2$-VCSS), we are given an undirected graph, and the objective is to find a $2$-edge-connected (resp.\ $2$-vertex-connected) spanning subgraph with the minimum number of edges.
Polynomial-time algorithms for \textsc{triangle-free $2$-matching} are known~\cite{HartD, R-HartD, PalK}, but both the algorithms and their analyses are quite complicated.
Fortunately, in the approximation algorithms for $2$-ECSS and $2$-VCSS, a PTAS for \textsc{triangle-free $2$-matching} can be used instead of an exact algorithm.

Motivated by the fact, a simple PTAS for \textsc{triangle-free $2$-matching} has been studied.
Bosch-Calvo, Grandoni, and Jabal Ameli~\cite{BGA} designed a simple PTAS for \textsc{triangle-free $2$-matching} based on local search.
Kobayashi and Noguchi~\cite{KN2025} later showed a natural and simple decomposition theorem for triangle-free $2$-matchings, which leads to a simpler validity proof of the PTAS.

Recently, Hommelsheim, Lindermayr, and Liu~\cite{HLL} and Jabal Ameli~\cite{Ameli} showed that a PTAS for \textsc{$C_{\le 4}$-free 2-matching} leads to further improvements of the approximation ratios for $2$-ECSS~\cite{HLL, Ameli} and $2$-VCSS~\cite{Ameli}.
In light of their results, the goal of the present paper is to design a PTAS for \textsc{$C_{\le 4}$-free 2-matching}.

\subsection{Our Results}

Our main result is the following theorem.

\begin{theorem} \label{main:thm}
    There is a PTAS for \textsc{$C_{\le 4}$-free 2-matching}.
\end{theorem}

\paragraph{Comparison with the PTAS for triangle-free $2$-matching.}
The PTAS for \textsc{triangle-free $2$-matching}~\cite{BGA,KN2025} searches for an augmenting trail of length $O(1/\varepsilon)$.
The approach can be viewed as a natural extension of the following fact.
In the maximum matching problem, a matching that admits no augmenting path of length $O(1/\varepsilon)$ is a $(1-\varepsilon)$-approximate solution.
Our PTAS does not restrict the search to augmenting trails.
Instead, it searches for an arbitrary edge set of size $2^{O(1/\varepsilon)}$ to be exchanged with the current solution (see \Cref{alg:main}).
Accordingly, our proof is also substantially different from theirs.
Nevertheless, our proof is relatively simple.

\paragraph*{Applications to 2-ECSS and 2-VCSS.}

By combining the result in~\cite{Ameli}\footnote{This work is a manuscript submitted to STOC 2027 (No.~1163). It was publicly available in the temporary repository of STOC 2027 submissions, which has since been taken down.} with Theorem~\ref{main:thm}, we obtain the following corollary.\footnote{Hommelsheim, Lindermayr, and Liu~\cite[Theorem~2]{HLL} also showed that a PTAS for \textsc{$C_{\le 4}$-free 2-matching} leads to an improved approximation ratio for $2$-ECSS.}

\begin{restatable}{corollary}{corapprox} \label{cor:2ecss-2vcss}
    For any fixed $\varepsilon > 0$, there exist a polynomial-time $(59/48 + \varepsilon)$-approximation algorithm for $2$-ECSS and a polynomial-time $(9/7 + \varepsilon)$-approximation algorithm for $2$-VCSS.
\end{restatable}

In particular, if $\varepsilon$ is sufficiently small, we obtain a polynomial-time $1.2292$-approximation algorithm for $2$-ECSS and a polynomial-time $1.2858$-approximation algorithm for $2$-VCSS.

\paragraph*{APX-Hardness of $C_{\le k}$-Free 2-Matching for $k \ge 5$.}

We complement \Cref{main:thm} by strengthening the NP-hardness for $k \ge 5$ to APX-hardness.
Here, \textsc{$C_{\le k}$-free 2-matching} denotes the problem of finding a $C_{\le k}$-free $2$-matching of maximum cardinality.
The proof is a simple reduction from a cycle cover problem shown to be APX-hard by Manthey~\cite{Manthey08}.

\begin{restatable}{theorem}{apxhard} \label{thm:apx-hardness}
For every fixed integer $k \ge 5$, \textsc{$C_{\le k}$-free 2-matching} is APX-hard.
In particular, there is no PTAS for \textsc{$C_{\le k}$-free 2-matching} unless $\mathrm{P} = \mathrm{NP}$.
\end{restatable}

Thus, unless $\mathrm{P} = \mathrm{NP}$, $k = 4$ is the largest $k$ for which \textsc{$C_{\le k}$-free 2-matching} admits a PTAS.

\subsection{Additional Related Work}

\paragraph{Restricted $2$-matchings.}
Restricted $2$-matchings, such as $C_{\le k}$-free $2$-matchings, have been studied extensively as relaxations of Hamilton cycles (see, e.g.,~\cite{Cun02,Tak17} and the references therein).
Polynomial-time algorithms for \textsc{$C_{\le 4}$-free 2-matching} are known for bipartite graphs~\cite{HARTVIGSEN2006,Pap2007} and for graphs of maximum degree at most three~\cite{BV10,HL11}.
For bipartite graphs, Takazawa~\cite{Tak17} gave a polynomial-time algorithm even for the case where only prescribed squares are forbidden.
For graphs of maximum degree at most three, B\'{e}rczi and V\'{e}gh~\cite{BV10} gave a polynomial-time algorithm even for the case where only prescribed triangles and squares are forbidden.
Iwamasa, Kobayashi, and Takazawa~\cite{IKT2024ESA,IKTsidma} gave a polynomial-time algorithm for general graphs when the forbidden triangles and squares are pairwise edge-disjoint.
Their result generalizes an earlier result of Nam~\cite{Nam94} for pairwise vertex-disjoint squares.
Kobayashi, Szab\'{o}, and Takazawa~\cite{KST12} proved a conjecture of Cunningham~\cite{Cun02} that the degree sequences of $C_{\le 4}$-free $2$-matchings form a jump system for every graph.
The weighted version of \textsc{$C_{\le 4}$-free 2-matching} is NP-hard even for bipartite graphs~\cite{Kira}.
For the weighted version of \textsc{triangle-free $2$-matching}, Bosch-Calvo, Grandoni, Kobayashi, and Noguchi~\cite{IPCO26} gave a PTAS based on local search.
Very recently, M\"{o}mke~\cite{Momke26} announced that the weighted version of \textsc{triangle-free $2$-matching} can be solved in polynomial time.

\paragraph{Augmenting paths.}
Russell~\cite{Russell01} proved an augmenting path theorem for $C_{\le 4}$-free $2$-matchings in general graphs (see also Cunningham~\cite{Cun02}).
The theorem guarantees that every $C_{\le 4}$-free $2$-matching that is not maximum admits an augmenting path.
However, the theorem neither bounds the length of an augmenting path nor gives an efficient way to find one.
Therefore, the theorem alone does not even imply a PTAS.

\paragraph{$2$-ECSS and $2$-VCSS.}
Both $2$-ECSS and $2$-VCSS are APX-hard~\cite{CL,CristG}.
For $2$-ECSS, the approximation ratio has been successively improved from $3/2$~\cite{KV} to $17/12$~\cite{CSS}, $4/3$~\cite{SV,HVV}, $118/89+\varepsilon$~\cite{GGA}, $13/10+\varepsilon$~\cite{KN}, $5/4$~\cite{BGGHJL25}, $5/4-\eta$ for some constant $\eta \ge 10^{-6}$~\cite{HLL}, and $1040/833 + \varepsilon$~\cite{Ameli}.
For $2$-VCSS, the approximation ratio has been successively improved from $5/3$~\cite{KV} to $3/2$~\cite{GVS93,CT00}, $10/7$~\cite{HV17}, $4/3$~\cite{BCGJ23}, $95/72+\varepsilon$~\cite{KN26}, $21/16+\varepsilon$~\cite{JKN26}, and $13/10 + \varepsilon$~\cite{Ameli}.

\section{Preliminaries} \label{sec:preliminaries}

Let $G = (V, E)$ be a simple undirected graph, i.e., $G$ has neither self-loops nor parallel edges, and let $n := |V|$.
For an edge set $F \subseteq E$ and a vertex $v \in V$, let $d_F(v)$ be the degree of $v$ in $(V, F)$, which is the number of edges in $F$ incident to $v$.
For a subgraph $G'$ of $G$, we denote by $V(G')$ and $E(G')$ the vertex set and the edge set of $G'$, respectively.
An edge set $M \subseteq E$ is called a \emph{2-matching} if $d_M(v) \le 2$ for every $v \in V$.
A \emph{square} (resp.\ \emph{triangle}) is an edge set that forms a cycle of length $4$ (resp.\ $3$).
Following previous work on restricted $2$-matchings~\cite{BV10,Tak17,IKT2024ESA,KN2025}, we consider a more general setting in which only prescribed triangles and squares are forbidden.
Since our argument does not depend on which triangles and squares are forbidden, we present our PTAS in the general setting.
Let $\mathcal{C}$ be a set of triangles and squares in $G$.
An edge set $F \subseteq E$ is called \emph{$\mathcal{C}$-free} if $F$ does not contain any member of $\mathcal{C}$ as a subset.
In this paper, we consider the following problem.

\begin{problemdef}
    \textsc{$\mathcal{C}$-Free 2-Matching}

    \textbf{Input:}
    A simple graph $G = (V, E)$ and a set $\mathcal{C}$ of triangles and squares in $G$

    \textbf{Output:}
    A $\mathcal{C}$-free 2-matching $M \subseteq E$ of maximum cardinality.
\end{problemdef}

This problem includes \textsc{$C_{\le 4}$-free 2-matching} and \textsc{triangle-free $2$-matching} as special cases when $\mathcal{C}$ is the set of all triangles and squares and the set of all triangles in $G$, respectively.
Therefore, a PTAS for \textsc{$\mathcal{C}$-Free 2-Matching} immediately implies a PTAS for \textsc{$C_{\le 4}$-free 2-matching}.

For edge sets $F, D \subseteq E$, we denote by $F \triangle D := (F \setminus D) \cup (D \setminus F)$ their symmetric difference.
For a graph $H$ with vertex set $V$ and vertices $u, v \in V$, let $\mathrm{dist}_H(u, v)$ denote the length of a shortest path between $u$ and $v$ in $H$, where $\mathrm{dist}_H(u, v) = \infty$ if no such path exists.
For $v \in V$ and a nonnegative integer $r$, let $B_H(v, r) := \{u \in V : \mathrm{dist}_H(u, v) \le r\}$ be the \emph{ball} of radius $r$ centered at $v$ in $H$.
We say that an edge set is \emph{contained in} $B_H(v, r)$ if both endpoints of each of its edges belong to $B_H(v, r)$.


\section{Our Algorithm} \label{sec:our_algo}
For $0 < \eps < 1$, let $K_\eps := 3^{\lceil 2c/\eps \rceil}$ with $c := 2 \cdot 3^6 - 1$.
Our algorithm is a simple local search described in Algorithm~\ref{alg:main}.
We begin with an initial solution $M = \emptyset$.
In each iteration, we find an edge set $F \subseteq E$ with $|F| \le K_\eps$ satisfying
\begin{equation}\tag{$*$}\label{eq:improving}
  M \triangle F \text{ is a $\mathcal{C}$-free 2-matching with } |M \triangle F| > |M|,
\end{equation}
and update $M$ to $M \triangle F$.
If no such edge set $F$ exists, we return $M$.

\begin{algorithm}[h]
    \caption{$(1 - \eps)$-approximation algorithm for \textsc{$\mathcal{C}$-Free 2-Matching}} \label{alg:main}
    $M \gets \emptyset$ \;
    \While{there exists $F \subseteq E$ with $|F| \le K_\eps$ satisfying the condition~\eqref{eq:improving}}{
        $M \gets M \triangle F$ \;
    }
    \Return{$M$}\;
\end{algorithm}

We fix an optimal solution $O$ of \textsc{$\mathcal{C}$-Free 2-Matching}, i.e., a $\mathcal{C}$-free 2-matching of maximum cardinality.
The validity of Algorithm~\ref{alg:main} can be proved by showing the existence of a desired edge set $F$ whenever the current solution $M$ is not a $(1 - \eps)$-approximate solution.
This is stated as the following lemma, which is the key ingredient of our PTAS.

\begin{lemma}\label{lem:local_search_main_proof}
Let $0 < \eps < 1$.
If a $\mathcal{C}$-free 2-matching $M$ satisfies $|M| < (1 - \eps)|O|$, then there exists an edge set $F \subseteq E$ with $|F| \le K_\eps$ satisfying the condition~\eqref{eq:improving}.
\end{lemma}

The proof of \Cref{lem:local_search_main_proof} is given in \Cref{subsec:proof_local_search}.
By using Lemma~\ref{lem:local_search_main_proof}, we obtain the following theorem.

\begin{theorem}\label{thm:ptas-matching}
For any fixed $0 < \eps < 1$, Algorithm~\ref{alg:main} computes a $\mathcal{C}$-free 2-matching $M$ with $|M| \ge (1 - \eps)|O|$ in $n^{2^{O(1/\eps)}}$ time.
In particular, there is a PTAS for \textsc{$\mathcal{C}$-Free 2-Matching}.
\end{theorem}

\begin{proof}
Throughout the algorithm, $M$ is a $\mathcal{C}$-free 2-matching.
Since $|M|$ increases by at least one in each iteration and every 2-matching has at most $n$ edges, the algorithm terminates after at most $n$ iterations.
In each iteration, the number of edge sets $F \subseteq E$ with $|F| \le K_\eps$ is at most $(|E| + 1)^{K_\eps} \le n^{2K_\eps}$, and the condition~\eqref{eq:improving} can be checked in polynomial time for each of them.
Since $K_\eps = 3^{\lceil 2c/\eps \rceil} = 2^{O(1/\eps)}$, the algorithm runs in $n^{2^{O(1/\eps)}}$ time.
When the algorithm terminates, no edge set $F \subseteq E$ with $|F| \le K_\eps$ satisfies~\eqref{eq:improving}, and hence $|M| \ge (1 - \eps)|O|$ by Lemma~\ref{lem:local_search_main_proof}.
\end{proof}

As mentioned in Section~\ref{sec:preliminaries}, Theorem~\ref{thm:ptas-matching} immediately implies Theorem~\ref{main:thm}.

\subsection{Proof of \Cref{lem:local_search_main_proof}} \label{subsec:proof_local_search}

In this subsection, we show that, for a $\mathcal{C}$-free 2-matching $M_0$ with $|M_0| < (1 - \eps)|O|$, there exists an edge set $F \subseteq E$ with $|F| \le K_\eps$ such that $M_0 \triangle F$ is a $\mathcal{C}$-free 2-matching with $|M_0 \triangle F| > |M_0|$.
Here, $M_0$ corresponds to the current solution in Algorithm~\ref{alg:main}.

We consider the graph $H := (V, M_0 \cup O)$.
Since both $M_0$ and $O$ are 2-matchings, every vertex has degree at most $4$ in $H$.
For an edge set $M \subseteq M_0 \cup O$, we define a potential function $\Phi$ by
\[
  \Phi(M) := |M \cap O| + \bigl|\{ v \in V : d_{M \cap O}(v) = 2 \}\bigr|.
\]
Since we have $2 \cdot \bigl|\{ v \in V : d_{M \cap O}(v) = 2 \}\bigr| \le \sum_{v \in V} d_{M \cap O}(v) = 2|M \cap O|$, we have
\begin{equation}\label{eq:Phi-bound}
  0 \le \Phi(M) \le 2|M \cap O| \le 2|O|.
\end{equation}


For an edge set $M \subseteq E$, we say that a vertex $v \in V$ is \emph{deficient} with respect to $M$ if $d_M(v) < d_O(v)$.
Since $O$ is a 2-matching, $d_O(v) - d_M(v) \le 2$ holds for every $v \in V$.

\paragraph*{Overview of the proof of \Cref{lem:local_search_main_proof}.}
Purely for the analysis, we transform $M_0$ step by step into $\mathcal{C}$-free 2-matchings $M_1, \ldots, M_t$ of the same size, until adding a single edge of $O$ to $M_t$ yields a larger $\mathcal{C}$-free 2-matching.
At each step, for every deficient vertex, we can locally either add an edge of $O$ to enlarge the current $\mathcal{C}$-free 2-matching, or replace one edge with an edge of $O$ to increase $\Phi$ without changing its size (\Cref{lem:local-exchange}).
The key point is that each such exchange affects only a small neighborhood in $H$ (\Cref{obs:locality}).
Hence, in each step, we perform $\Omega(\eps|O|)$ such local exchanges simultaneously in disjoint neighborhoods so that they do not interfere with one another (\Cref{obs:simultaneous}).
Thus $\Phi$ increases by $\Omega(\eps|O|)$ per step.
Since $0 \le \Phi(M_i) \le 2|O|$ by~\eqref{eq:Phi-bound}, the transformation terminates in $t = O(1/\eps)$ steps.

For $M_t$, adding a single edge of $O$ yields a larger $\mathcal{C}$-free 2-matching.
Starting from this single edge, we work backward from $M_t$ to $M_0$, maintaining for each $M_i$ an edge set $F$ such that $M_i \triangle F$ is a larger $\mathcal{C}$-free 2-matching.
In each step, by locality, we only need to keep the exchanges near $F$, which multiplies $|F|$ by at most $3$ (\Cref{lem:transfer}).
Repeating this back to $M_0$ proves the existence of an edge set $F$ of size at most $3^t = 2^{O(1/\eps)}$ such that $M_0 \triangle F$ is a $\mathcal{C}$-free 2-matching with $|M_0 \triangle F| > |M_0|$.

\paragraph*{Local exchanges.}
We now prove \Cref{lem:local_search_main_proof}.
The following lemma shows that, for each deficient vertex $u$, we can either add an edge or increase $\Phi$ by changing two edges near $u$.

\begin{lemma}\label{lem:local-exchange}
Let $M \subseteq M_0 \cup O$ be a $\mathcal{C}$-free 2-matching, and let $u \in V$ be a deficient vertex with respect to $M$.
Then at least one of the following holds:
\begin{enumerate}
  \item[(i)] there exists an edge $uv \in O \setminus M$ such that $M \cup \{uv\}$ is a $\mathcal{C}$-free 2-matching;
  \item[(ii)] there exist edges $uv \in O \setminus M$ and $vw \in M$ such that $M \triangle \{uv, vw\}$ is a $\mathcal{C}$-free 2-matching with $\Phi(M \triangle \{uv, vw\}) > \Phi(M)$.
\end{enumerate}
\end{lemma}

\begin{proof}
Since $u$ is deficient, we have $d_M(u) < d_O(u) \le 2$.
In particular, $d_M(u) \le 1$, and the set $X$ of edges in $O \setminus M$ incident to $u$ is nonempty.
We distinguish two cases depending on whether there exists an edge $uv \in X$ such that $M \cup \{uv\}$ is $\mathcal{C}$-free.

\medskip
\noindent\textbf{Case 1:
There exists an edge $uv \in X$ such that $M \cup \{uv\}$ is $\mathcal{C}$-free.}
If $d_M(v) \le 1$, then $M \cup \{uv\}$ is a 2-matching (since $d_M(u) \le 1$ as well), and hence~(i) holds.

Suppose instead that $d_M(v) = 2$.
Since $uv \in O \setminus M$ and $d_O(v) \le 2$, at most one edge of $M$ incident to $v$ belongs to $O$, so there exists an edge $vw \in M \setminus O$.
Let $M' := M \triangle \{uv, vw\} = (M \setminus \{vw\}) \cup \{uv\}$.
Then $d_{M'}(u) = d_M(u) + 1 \le 2$, $d_{M'}(v) = d_M(v) = 2$, $d_{M'}(w) = d_M(w) - 1 \le 1$, and all other degrees are unchanged, so $M'$ is a 2-matching.
The 2-matching $M'$ is also $\mathcal{C}$-free because $M' \subseteq M \cup \{uv\}$.
Moreover, since $uv \in O \setminus M$ and $vw \in M \setminus O$, we have $M' \cap O = (M \cap O) \cup \{uv\}$.
Hence $|M' \cap O| = |M \cap O| + 1$ and $d_{M \cap O}(x) \le d_{M' \cap O}(x) \le 2$ for every $x \in V$, which implies $\Phi(M') > \Phi(M)$.
Therefore,~(ii) holds.

\medskip
\noindent\textbf{Case 2:
$M \cup \{uv\}$ is not $\mathcal{C}$-free for any $uv \in X$.}
We first observe the structure of $(V, M)$ around $u$.
For any $uv \in X$, since $M$ is $\mathcal{C}$-free while $M \cup \{uv\}$ is not, there exists a cycle $Q \in \mathcal{C}$ with $uv \in Q \subseteq M \cup \{uv\}$.
Because every member of $\mathcal{C}$ is a triangle or a square, $Q \setminus \{uv\}$ is a path in $(V, M)$ between $u$ and $v$ of length $2$ or $3$.
In particular, $1 \le d_M(u) < d_O(u) \le 2$, so $d_M(u) = 1$ and $d_O(u) = 2$.
Thus the connected component of $(V, M)$ containing $u$ is a path with $u$ as an endpoint.
We denote the path by $p_0 p_1 \cdots p_k$ with $p_0 = u$.
Since $Q \setminus \{uv\}$ is a path of length $2$ or $3$ in $(V, M)$ starting at $p_0 = u$, we have $v = p_j$ for some $j \in \{2, 3\}$ (so $X \subseteq \{u p_2, u p_3\}$).

For any edge $u p_j \in X$ ($j \in \{2, 3\}$), we have $p_{j-1} p_j \in M$, and the edge set
\[
  M' := M \triangle \{u p_j, p_{j-1} p_j\} = (M \setminus \{p_{j-1} p_j\}) \cup \{u p_j\}
\]
is a $\mathcal{C}$-free 2-matching.
Indeed, replacing $p_{j-1} p_j$ with $u p_j$ transforms the path component $p_0 p_1 \cdots p_k$ into the path $p_{j-1} \cdots p_1 p_0 p_j \cdots p_k$ while leaving all other connected components of $(V, M)$ unchanged.
Hence $M'$ is a 2-matching, and it is $\mathcal{C}$-free because $M \setminus \{p_{j-1} p_j\}$ is $\mathcal{C}$-free and $u p_j$ lies in no cycle of $(V, M')$.
It therefore remains to find $u p_j \in X$ such that $\Phi(M \triangle \{u p_j, p_{j-1} p_j\}) > \Phi(M)$.

\smallskip
\noindent\textbf{Case 2-(a):
There exists $u p_j \in X$ ($j \in \{2, 3\}$) such that $p_{j-1} p_j \notin O$.}
Let $M' := M \triangle \{u p_j, p_{j-1} p_j\}$.
Then $M' \cap O = (M \cap O) \cup \{u p_j\}$, so $\Phi(M') > \Phi(M)$ by the same argument as in Case~1.
Hence~(ii) holds with $v = p_j$ and $w = p_{j-1}$.

\smallskip
\noindent\textbf{Case 2-(b):
$p_{j-1} p_j \in O$ for every $u p_j \in X$.}
We first show that $|X| = 1$.
Assume to the contrary that $|X| \ge 2$.
Since $X \subseteq \{u p_2, u p_3\}$, we have $X = \{u p_2, u p_3\}$.
By the assumption of Case~2-(b), both $p_1 p_2$ and $p_2 p_3$ belong to $O$.
Together with $u p_2 \in X \subseteq O$, the vertex $p_2$ is incident to three distinct edges $u p_2, p_1 p_2, p_2 p_3 \in O$, contradicting $d_O(p_2) \le 2$.

Hence $X = \{u p_j\}$ for a unique $j \in \{2, 3\}$.
Since $d_O(u) = 2$ and $u p_j$ is the only edge in $O \setminus M$ incident to $u$, the other edge of $O$ incident to $u$ must belong to $M$.
Because $u p_1$ is the unique edge of $M$ incident to $u$, we obtain $u p_1 \in O$.

\begin{figure}[t]
\centering
\begin{tikzpicture}[
  vtx/.style={circle, draw, fill=white, inner sep=0pt, minimum size=5pt},
  full/.style={circle, draw, fill=black, inner sep=0pt, minimum size=5pt},
  medge/.style={line width=0.8pt},                                   
  oedge/.style={line width=1.2pt, line cap=round,
                dash pattern=on 0pt off 2.4pt},                      
]
  \def\MOedge(#1,#2){%
    \draw[medge] ($(#1)!1.6pt!90:(#2)$) -- ($(#2)!1.6pt!-90:(#1)$);
    \draw[oedge] ($(#1)!1.6pt!-90:(#2)$) -- ($(#2)!1.6pt!90:(#1)$);
  }

  \coordinate (u)  at (0,1.6);
  \coordinate (p1) at (1.6,1.6);
  \coordinate (p2) at (1.6,0);
  \coordinate (p3) at (0,0);
  \MOedge(u,p1)
  \draw[medge] (p1) -- (p2);
  \MOedge(p2,p3)
  \draw[oedge] (u) -- (p3);
  \node[vtx, label=above left:{$u$}]    at (u)  {};
  \node[vtx, label=above right:{$p_1$}] at (p1) {};
  \node[vtx, label=below right:{$p_2$}] at (p2) {};
  \node[vtx, label=below left:{$p_3$}]  at (p3) {};

  \draw[-{Stealth[length=3mm]}, line width=0.8pt] (2.5,0.8) --
    node[above=2pt] {$\triangle\, \{up_3,\, p_2p_3\}$} (5.0,0.8);

  \begin{scope}[xshift=5.9cm]
    \coordinate (u)  at (0,1.6);
    \coordinate (p1) at (1.6,1.6);
    \coordinate (p2) at (1.6,0);
    \coordinate (p3) at (0,0);
    \MOedge(u,p1)
    \draw[medge] (p1) -- (p2);
    \draw[oedge] (p2) -- (p3);
    \MOedge(p3,u)
    \node[full, label=above left:{$u$}]   at (u)  {};
    \node[vtx, label=above right:{$p_1$}] at (p1) {};
    \node[vtx, label=below right:{$p_2$}] at (p2) {};
    \node[vtx, label=below left:{$p_3$}]  at (p3) {};
  \end{scope}

  \begin{scope}[yshift=-1.25cm, xshift=-1.25cm]
    \draw[medge] (0.85,0) -- (1.55,0); \node[anchor=west] at (1.65,0) {$M$};
    \draw[oedge] (2.65,0) -- (3.35,0); \node[anchor=west] at (3.45,0) {$O$};
    \node[full] at (4.55,0) {};        \node[anchor=west] at (4.7,0) {vertex of degree two in $(V, M \cap O)$};
  \end{scope}
\end{tikzpicture}
\caption{Case 2-(b) in the proof of Lemma~\ref{lem:local-exchange}, where $v = p_3$ and $w = p_2$. Replacing $p_2p_3$ with $up_3$ keeps $|M \cap O|$ and increases the number of vertices of degree two in $(V, M \cap O)$ by one.}
\label{fig:local-exchange-last}
\end{figure}
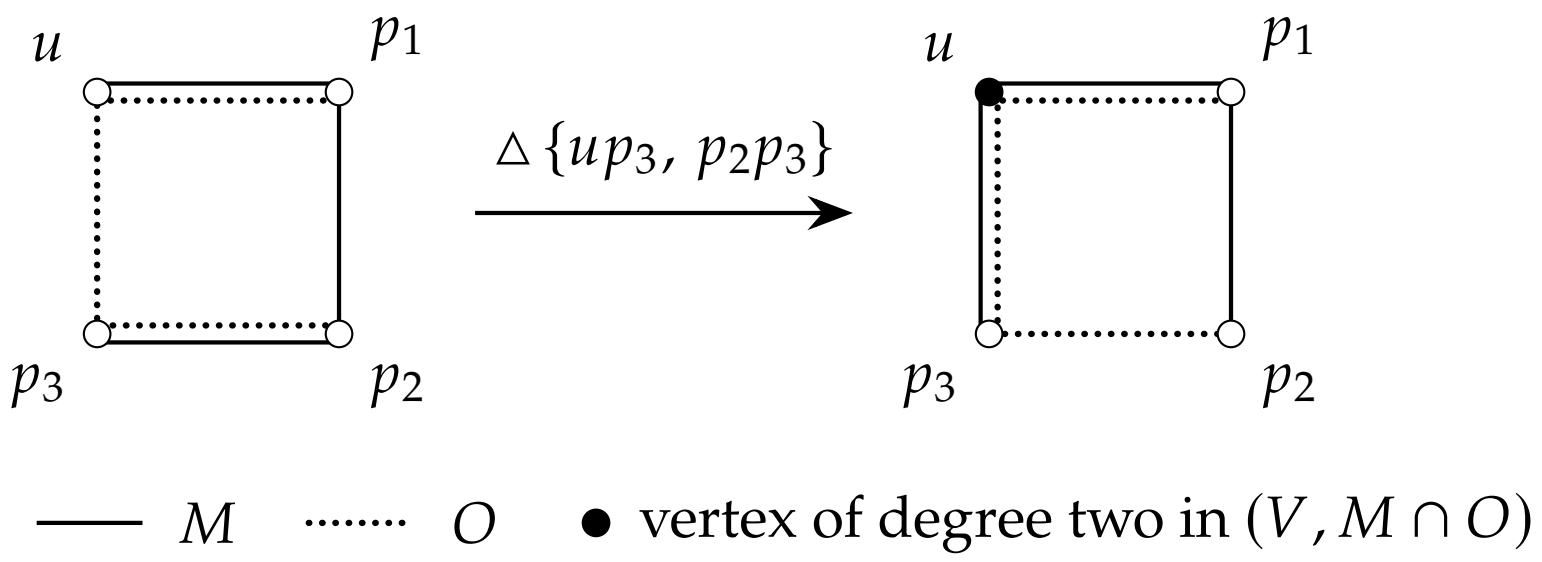

Let $Q \in \mathcal{C}$ be a cycle with $u p_j \in Q \subseteq M \cup \{u p_j\}$.
Since the unique path in $(V, M)$ between $u = p_0$ and $p_j$ is $p_0 p_1 \cdots p_j$, we have $Q = \{p_0 p_1, \ldots, p_{j-1} p_j, u p_j\}$.
If $j = 2$, then $Q = \{u p_1, p_1 p_2, u p_2\} \subseteq O$ (since $u p_1 \in O$, $p_1 p_2 \in O$ by the assumption of Case~2-(b), and $u p_2 \in X \subseteq O$), contradicting that $O$ is $\mathcal{C}$-free.
Hence $j = 3$ and $Q = \{u p_1, p_1 p_2, p_2 p_3, u p_3\}$.
Since $u p_1, p_2 p_3, u p_3 \in O$ and $O$ is $\mathcal{C}$-free, we must have $p_1 p_2 \notin O$.

Now let $M' := M \triangle \{u p_3, p_2 p_3\} = (M \setminus \{p_2 p_3\}) \cup \{u p_3\}$ (see Figure~\ref{fig:local-exchange-last}).
Since $p_2 p_3 \in M \cap O$ and $u p_3 \in O \setminus M$, we have
\[
  M' \cap O = \bigl((M \cap O) \setminus \{p_2 p_3\}\bigr) \cup \{u p_3\}.
\]
Thus $|M' \cap O| = |M \cap O|$, and $d_{M' \cap O}(x) = d_{M \cap O}(x)$ for every $x \in V \setminus \{u, p_2\}$ (at $p_3$, removing $p_2 p_3$ and adding $u p_3$ leaves the degree in $M \cap O$ unchanged).
At $u$, the unique edge of $M$ incident to $u$ is $u p_1 \in O$, so $d_{M \cap O}(u) = 1$ and $d_{M' \cap O}(u) = 2$.
At $p_2$, the only edges of $M$ incident to $p_2$ are $p_1 p_2 \notin O$ and $p_2 p_3 \in O$, so $d_{M \cap O}(p_2) = 1$ and $d_{M' \cap O}(p_2) = 0$.
Therefore, $\bigl|\{x \in V : d_{M' \cap O}(x) = 2\}\bigr| = \bigl|\{x \in V : d_{M \cap O}(x) = 2\}\bigr| + 1$, which gives $\Phi(M') = \Phi(M) + 1 > \Phi(M)$.
Hence~(ii) holds with $v = p_3$ and $w = p_2$.
\end{proof}

When (ii) of Lemma~\ref{lem:local-exchange} holds, we call the edge set $S_u := \{uv, vw\}$ in (ii) a \emph{local exchange} at $u$ with respect to $M$.
The following observation shows that a local exchange affects only a small neighborhood of $u$ in $H = (V, M_0 \cup O)$.

\begin{observation}\label{obs:locality}
Let $M \subseteq M_0 \cup O$ be a $\mathcal{C}$-free 2-matching, and let $S_u = \{uv, vw\}$ be a local exchange at $u$ with respect to $M$.
Then the following hold:
\begin{enumerate}
  \item[(1)] $u, v, w \in B_H(u, 2)$;
  \item[(2)] every member $Q \in \mathcal{C}$ with $Q \subseteq M_0 \cup O$ and $Q \cap S_u \neq \emptyset$ is contained in $B_H(u, 3)$.
\end{enumerate}
\end{observation}

Indeed, (1) holds because $uv \in O$ and $vw \in M \subseteq M_0 \cup O$ are edges of $H$, so $\mathrm{dist}_H(u, v) \le 1$ and $\mathrm{dist}_H(u, w) \le 2$.
For (2), let $e \in Q \cap S_u$.
Since $Q$ is a cycle of length at most $4$ with $Q \subseteq M_0 \cup O$, every vertex of $Q$ is either an endpoint of $e$ or adjacent in $Q$ (and hence in $H$) to an endpoint of $e$, and thus belongs to $B_H(u, 3)$ by~(1).

Using Observation~\ref{obs:locality}, we next show that local exchanges at deficient vertices with pairwise distance at least $7$ in $H$ can be performed simultaneously.

\begin{observation}\label{obs:simultaneous}
Let $M \subseteq M_0 \cup O$ be a $\mathcal{C}$-free 2-matching, and let $U$ be a set of deficient vertices with respect to $M$ such that $\mathrm{dist}_H(u, u') \ge 7$ for any distinct $u, u' \in U$.
For each $u \in U$, let $S_u$ be a local exchange at $u$ with respect to $M$.
Then $M \triangle \bigcup_{u \in U} S_u$ is a $\mathcal{C}$-free 2-matching with $|M \triangle \bigcup_{u \in U} S_u| = |M|$ and
\[
  \Phi\Bigl(M \triangle \bigcup_{u \in U} S_u\Bigr) \ge \Phi(M) + |U|.
\]
\end{observation}

Indeed, let $M' := M \triangle \bigcup_{u \in U} S_u$.
Since $\mathrm{dist}_H(u, u') \ge 7$ for distinct $u, u' \in U$, the balls $B_H(u, 3)$ ($u \in U$) are pairwise disjoint, and hence the edge sets $S_u$ ($u \in U$) are pairwise vertex-disjoint by Observation~\ref{obs:locality}~(1).
Thus, if a vertex $x$ is incident to an edge of $S_u$, then $d_{M'}(x) = d_{M \triangle S_u}(x)$, and if $x$ is incident to no edge of $\bigcup_{u \in U} S_u$, then $d_{M'}(x) = d_M(x)$.
Hence $M'$ is a 2-matching because $M$ and every $M \triangle S_u$ are 2-matchings.
Moreover, $|M'| = |M|$ since each $S_u = \{uv, vw\}$ adds $uv \notin M$ and removes $vw \in M$.
Every $Q \in \mathcal{C}$ with $Q \subseteq M_0 \cup O$ intersects $S_u$ for at most one $u \in U$, since $Q \cap S_u \neq \emptyset$ implies that $Q$ is contained in $B_H(u, 3)$ by Observation~\ref{obs:locality}~(2).
Hence $Q \cap M'$ equals $Q \cap M$ or $Q \cap (M \triangle S_u)$ for some $u \in U$, and thus $Q \not\subseteq M'$ because $M$ and $M \triangle S_u$ are $\mathcal{C}$-free.
Since $M' \subseteq M_0 \cup O$, it follows that $M'$ is $\mathcal{C}$-free.
Finally, since the edge sets $S_u$ ($u \in U$) are pairwise vertex-disjoint, the change in $\Phi$ is the sum of the changes caused by the individual $S_u$, and hence
\[
  \Phi(M') - \Phi(M) = \sum_{u \in U} \bigl(\Phi(M \triangle S_u) - \Phi(M)\bigr) \ge |U|,
\]
where the inequality holds because $\Phi(M \triangle S_u) > \Phi(M)$ and $\Phi$ is integer-valued.

\paragraph*{Transformation of $M_0$.}
We now transform $M_0$ repeatedly as follows.
Starting with $i = 0$, while (i) of Lemma~\ref{lem:local-exchange} does not hold for any deficient vertex with respect to $M_i$, we do the following.
We choose a maximal set $U_i$ of deficient vertices with respect to $M_i$ such that $\mathrm{dist}_H(u, u') \ge 7$ for any distinct $u, u' \in U_i$.
For each $u \in U_i$, we choose a local exchange $S_u$ at $u$ with respect to $M_i$, which exists by Lemma~\ref{lem:local-exchange}.
Then we set $M_{i+1} := M_i \triangle \bigcup_{u \in U_i} S_u$.

By Observation~\ref{obs:simultaneous}, each $M_i$ is a $\mathcal{C}$-free 2-matching with $M_i \subseteq M_0 \cup O$ and $|M_i| = |M_0|$, and it satisfies $\Phi(M_{i+1}) \ge \Phi(M_i) + |U_i|$.

We now bound the number of steps.
Let $g := |O| - |M_0|$, which satisfies $g > \eps|O| > 0$ by the assumption $|M_0| < (1 - \eps)|O|$.
For each step $i$, let $D_i := \{x \in V : d_{M_i}(x) < d_O(x)\}$ be the set of deficient vertices with respect to $M_i$.
Since $|M_i| = |M_0|$, $d_O(x) - d_{M_i}(x) \le 2$ for every $x \in D_i$, and $d_O(x) - d_{M_i}(x) \le 0$ for every $x \in V \setminus D_i$, we have
\[
  2g = 2(|O| - |M_i|) = \sum_{x \in V} \bigl(d_O(x) - d_{M_i}(x)\bigr) \le \sum_{x \in D_i} \bigl(d_O(x) - d_{M_i}(x)\bigr) \le 2|D_i|,
\]
and hence $|D_i| \ge g$.
By the maximality of $U_i$, every vertex in $D_i$ has distance at most $6$ in $H$ from some $u \in U_i$, so $D_i \subseteq \bigcup_{u \in U_i} B_H(u, 6)$.
Since every vertex has degree at most $4$ in $H$, each $u \in U_i$ satisfies
\[
  |B_H(u, 6)| \le 1 + \sum_{j=1}^{6} 4 \cdot 3^{j-1} = 2 \cdot 3^6 - 1 = c.
\]
Hence $g \le |D_i| \le \sum_{u \in U_i} |B_H(u, 6)| \le c\,|U_i|$, which gives $|U_i| \ge g/c$ and thus $\Phi(M_{i+1}) \ge \Phi(M_i) + g/c$.
Since $0 \le \Phi(M_i) \le 2|O|$ by~\eqref{eq:Phi-bound} and $g/c > 0$, the process must terminate.
Let $M_t$ be the 2-matching when the process terminates.
Then (i) of Lemma~\ref{lem:local-exchange} holds for some deficient vertex with respect to $M_t$, and since $t \cdot (g/c) \le \Phi(M_t) - \Phi(M_0) \le 2|O|$, we have
\[
  t \le \frac{2|O|}{g/c} = \frac{2c|O|}{g} < \frac{2c}{\eps}.
\]

\paragraph*{Backward induction from $M_t$ to $M_0$.}
For a $\mathcal{C}$-free 2-matching $M \subseteq M_0 \cup O$ with $|M| < |O|$, let $s(M)$ denote the minimum size of an edge set $F \subseteq M_0 \cup O$ such that $M \triangle F$ is a $\mathcal{C}$-free 2-matching with $|M \triangle F| > |M|$.
Such an edge set $F$ exists because $F = M \triangle O \subseteq M_0 \cup O$ satisfies $M \triangle F = O$.
By definition, to prove Lemma~\ref{lem:local_search_main_proof}, it suffices to show that $s(M_0) \le K_\eps$.
Since (i) of Lemma~\ref{lem:local-exchange} holds for some deficient vertex with respect to $M_t$, there exists $uv \in O \setminus M_t$ such that $M_t \cup \{uv\}$ is a $\mathcal{C}$-free 2-matching, and hence $s(M_t) = 1$.
The following lemma bounds $s(M_i)$ in terms of $s(M_{i+1})$.

\begin{lemma}\label{lem:transfer}
For each $i \in \{0, 1, \ldots, t - 1\}$, it holds that $s(M_i) \le 3\, s(M_{i+1})$.
\end{lemma}

\begin{proof}
Let $F \subseteq M_0 \cup O$ be an edge set with $|F| = s(M_{i+1})$ such that $M_{i+1} \triangle F$ is a $\mathcal{C}$-free 2-matching with $|M_{i+1} \triangle F| > |M_{i+1}|$.
Let $U' \subseteq U_i$ be the set of vertices $u \in U_i$ such that some edge in $F$ is contained in $B_H(u, 3)$ (see Figure~\ref{fig:partial-exchanges}).
Instead of performing the local exchanges $S_u$ for all $u \in U_i$, we perform on $M_i$ only the local exchanges $S_u$ with $u \in U'$, and then take the symmetric difference with $F$.

\begin{figure}[t]
\centering
\begin{tikzpicture}[
  ctr/.style={circle, fill=black, inner sep=0pt, minimum size=4pt},
  pt/.style={circle, fill=black, inner sep=0pt, minimum size=2.6pt},
  sx/.style={line width=1.4pt},                         
  fe/.style={line width=1.4pt, red!80!black, dashed},   
  near/.style={draw, fill=gray!25, line width=0.6pt},   
  far/.style={draw, fill=white, line width=0.6pt},      
  inner/.style={draw=gray, densely dotted, line width=0.5pt},
]
  \def\BallOut{1.1}   
  \def\BallIn{0.73}   

  \foreach \x/\y/\s in {0/0/near, 3.3/0.8/far, 6.6/0/far, 1.6/-2.4/near, 5.0/-2.3/far}{
    \draw[\s] (\x,\y) circle (\BallOut);
    \draw[inner] (\x,\y) circle (\BallIn);
  }

  \foreach \x/\y in {0/0, 3.3/0.8, 6.6/0, 1.6/-2.4, 5.0/-2.3}{
    \begin{scope}[shift={(\x,\y)}]
      \draw[sx] (0,0) -- (19:0.37) -- (-20:\BallIn);
      \node[ctr] at (0,0) {};
      \node[pt] at (19:0.37) {};
      \node[pt] at (-20:\BallIn) {};
    \end{scope}
  }

  \draw[fe] ($(0,0)+(150:\BallOut)$) coordinate (f1) -- ($(0,0)+(100:\BallOut)$) coordinate (f2)
            -- ($(0,0)+(60:\BallIn)$) coordinate (f3);
  \draw[fe] ($(1.6,-2.4)+(-75:\BallOut)$) coordinate (f4) -- ($(1.6,-2.4)+(-130:\BallIn)$) coordinate (f5);
  \draw[fe] ($(6.6,0)+(157:\BallOut)$) coordinate (f6) -- (4.85,1.25) coordinate (f7)
            -- (4.9,1.85) coordinate (f8);
  \draw[fe] (3.2,-1.0) coordinate (f9) -- (3.7,-1.3) coordinate (f10);
  \foreach \p in {f1,f2,f3,f4,f5,f6,f7,f8,f9,f10}
    \node[pt] at (\p) {};

  \node[anchor=north east, inner sep=2pt] at (3.3,0.8) {$u$};
  \node at (3.7,1.2) {$S_u$};
  \draw[gray, line width=0.4pt] (3.665,0.168) -- (3.9,-0.45)
    node[anchor=north, inner sep=1pt, black] {$B_H(u,2)$};
  \draw[gray, line width=0.4pt] (2.52,1.58) -- (2.15,1.95)
    node[anchor=south east, inner sep=1pt, black] {$B_H(u,3)$};

  \begin{scope}[shift={(8.6,0.9)}]
    \draw[near] (0,0) circle (0.22);
    \node[anchor=west] at (0.35,0) {$B_H(u,3)$ with $u \in U'$};
    \draw[far] (0,-0.75) circle (0.22);
    \node[anchor=west] at (0.35,-0.75) {$B_H(u,3)$ with $u \in U_i \setminus U'$};
    \draw[sx] (-0.3,-1.5) -- (0.3,-1.5);
    \node[anchor=west] at (0.35,-1.5) {$S_u$};
    \draw[fe] (-0.3,-2.25) -- (0.3,-2.25);
    \node[anchor=west] at (0.35,-2.25) {$F$};
  \end{scope}
\end{tikzpicture}
\caption{The balls $B_H(u, 3)$ ($u \in U_i$) are pairwise disjoint. The shaded balls, which correspond to $u \in U'$, contain some edge in $F$. We perform the local exchanges $S_u$ only in the shaded balls.}
\label{fig:partial-exchanges}
\end{figure}
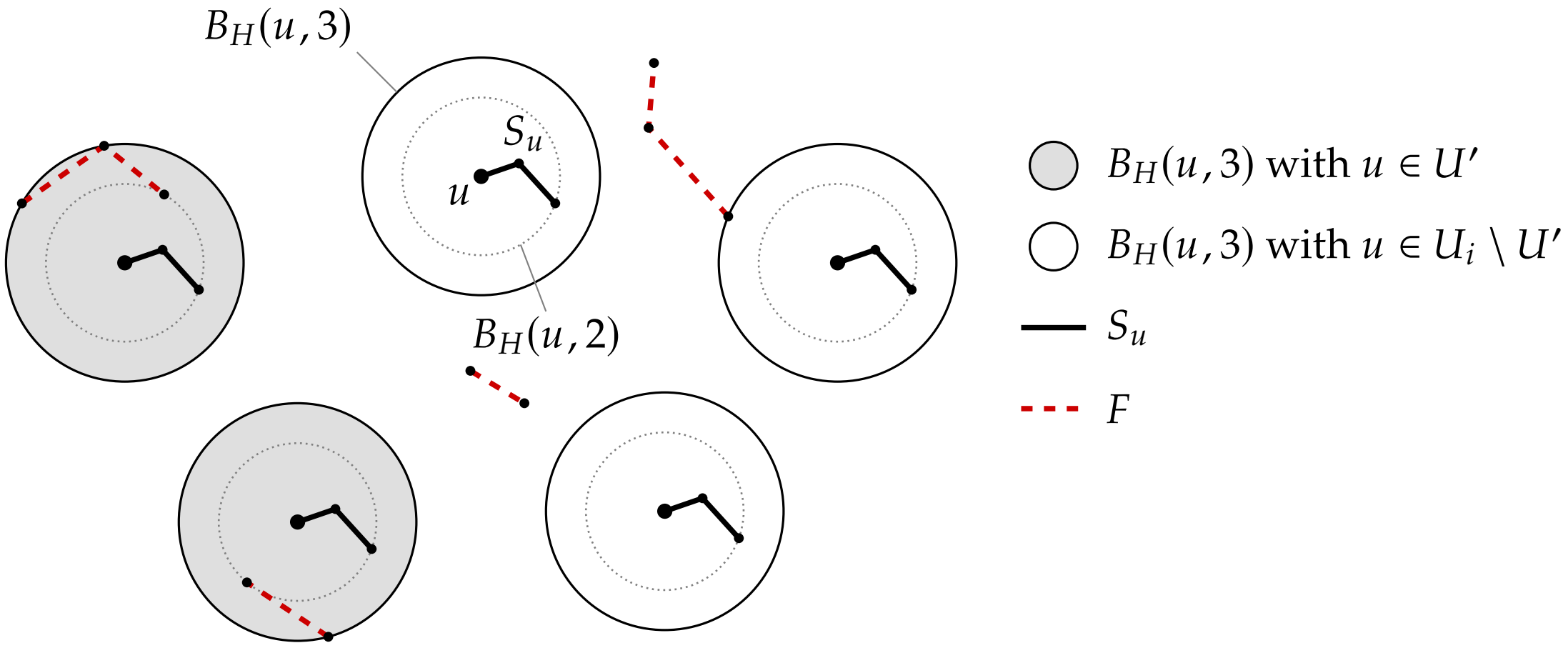

Let $M_i' := M_i \triangle \bigcup_{u \in U'} S_u$ and $R := \bigcup_{u \in U_i \setminus U'} S_u$.
Since $U' \subseteq U_i$ also satisfies $\mathrm{dist}_H(u, u') \ge 7$ for all distinct $u, u' \in U'$, Observation~\ref{obs:simultaneous} implies that $M_i'$ is a $\mathcal{C}$-free 2-matching with $|M_i'| = |M_i|$.
Moreover, since the balls $B_H(u, 3)$ ($u \in U_i$) are pairwise disjoint, the sets $S_u$ ($u \in U_i$) are pairwise disjoint by Observation~\ref{obs:locality}~(1).
Hence $M_{i+1} = M_i' \triangle R$, and consequently (see Figure~\ref{fig:transfer})
\[
  (M_i' \triangle F) \triangle (M_{i+1} \triangle F) = M_i' \triangle M_{i+1} = R.
\]

\begin{figure}[t]
\centering
\begin{tikzcd}[column sep=7.5em, row sep=4em,
               every label/.append style={font=\normalsize}]
M_i \arrow[r, "\triangle \bigcup_{u \in U'} S_u"']
    \arrow[rr, bend left=8, start anchor=north east, end anchor=north west,
           "\triangle \bigcup_{u \in U_i} S_u"] &
M_i' \arrow[r, "\triangle R"'] \arrow[d, "\triangle F"'] &
M_{i+1} \arrow[d, "\triangle F"] \\
& M_i' \triangle F \arrow[r, "\triangle R"] &
M_{i+1} \triangle F
\end{tikzcd}
\caption{Relation among the edge sets in the proof of Lemma~\ref{lem:transfer}, where $R = \bigcup_{u \in U_i \setminus U'} S_u$.}
\label{fig:transfer}
\end{figure}
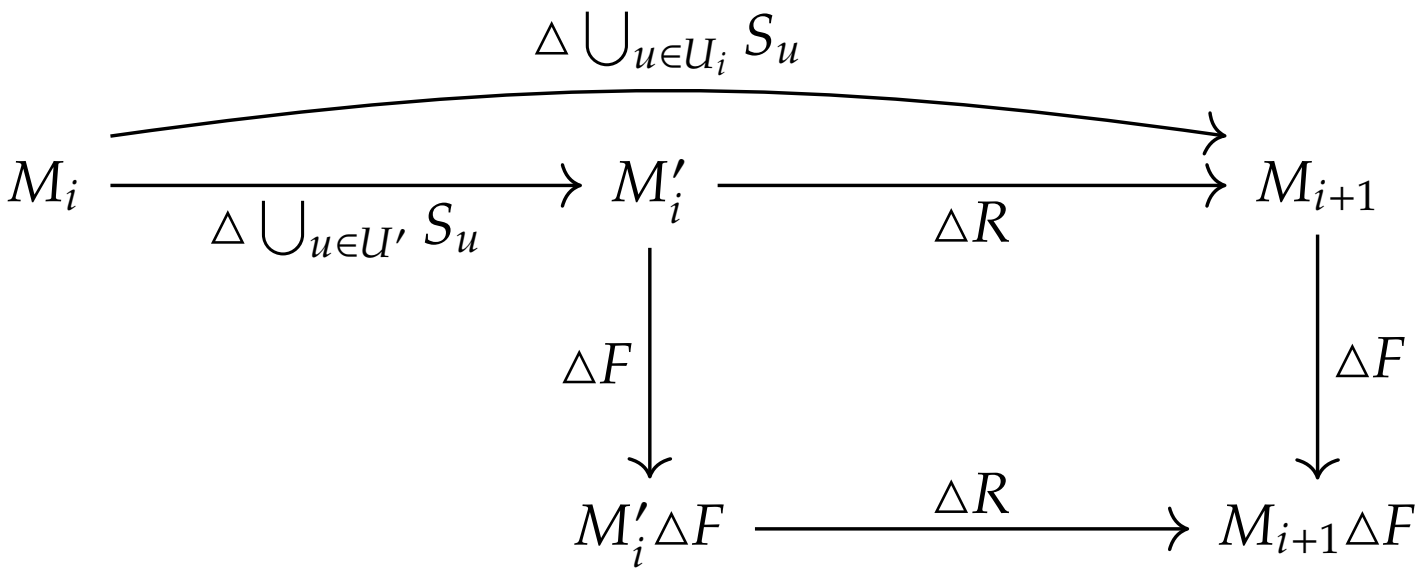

To bound $s(M_i)$ by using $F$, we first show the following claim.

\begin{claim}\label{clm:transfer}
The edge set $M_i' \triangle F$ is a $\mathcal{C}$-free 2-matching with $|M_i' \triangle F| > |M_i|$.
\end{claim}

\begin{proof}[Proof of \Cref{clm:transfer}]
To show $|M_i' \triangle F| > |M_i|$, note that for every $u \in U_i \setminus U'$, each edge of $S_u$ is contained in $B_H(u, 2) \subseteq B_H(u, 3)$ by Observation~\ref{obs:locality}~(1), whereas no edge of $F$ is contained in $B_H(u, 3)$ by the definition of $U'$.
Thus $F \cap R = \emptyset$, and hence $M_i' \cap F = M_{i+1} \cap F$ because $M_i' \triangle M_{i+1} = R$.
Therefore,
\[
  |M_i' \triangle F| - |M_i'|
  = |F \setminus M_i'| - |F \cap M_i'|
  = |F \setminus M_{i+1}| - |F \cap M_{i+1}|
  = |M_{i+1} \triangle F| - |M_{i+1}| > 0.
\]
Since $|M_i'| = |M_i|$, we obtain $|M_i' \triangle F| > |M_i|$.

Next, we show that $d_{M_i' \triangle F}(x) \le 2$ for every $x \in V$.
If $x$ is incident to no edge of $R$, then $d_{M_i' \triangle F}(x) = d_{M_{i+1} \triangle F}(x) \le 2$ because $(M_i' \triangle F) \triangle (M_{i+1} \triangle F) = R$.
Otherwise, $x$ is incident to an edge of $S_u$ for some $u \in U_i \setminus U'$, and hence $x \in B_H(u, 2)$ by Observation~\ref{obs:locality}~(1).
Then every edge of $H$ incident to $x$ is contained in $B_H(u, 3)$.
Since $u \notin U'$ and $F \subseteq M_0 \cup O$, no edge of $F$ is incident to $x$, and thus $d_{M_i' \triangle F}(x) = d_{M_i'}(x) \le 2$.

Finally, we show that $M_i' \triangle F$ is $\mathcal{C}$-free, that is, $Q \not\subseteq M_i' \triangle F$ for every $Q \in \mathcal{C}$.
Let $Q \in \mathcal{C}$.
Since $M_i' \triangle F \subseteq M_0 \cup O$, we may assume that $Q \subseteq M_0 \cup O$.
If $Q \cap R = \emptyset$, then $Q \cap (M_i' \triangle F) = Q \cap (M_{i+1} \triangle F)$, and hence $Q \not\subseteq M_i' \triangle F$ because $M_{i+1} \triangle F$ is $\mathcal{C}$-free.
Otherwise, $Q \cap S_u \neq \emptyset$ for some $u \in U_i \setminus U'$, and hence $Q$ is contained in $B_H(u, 3)$ by Observation~\ref{obs:locality}~(2).
Since $u \notin U'$, we have $Q \cap F = \emptyset$, and hence $Q \cap (M_i' \triangle F) = Q \cap M_i'$.
Thus $Q \not\subseteq M_i' \triangle F$ because $M_i'$ is $\mathcal{C}$-free.
\end{proof}

We now derive \Cref{lem:transfer} from \Cref{clm:transfer}.
Let $F' := \bigl(\bigcup_{u \in U'} S_u\bigr) \triangle F \subseteq M_0 \cup O$.
Since $M_i \triangle F' = M_i' \triangle F$, \Cref{clm:transfer} implies $s(M_i) \le |F'|$.
Moreover, since the pairwise disjoint balls $B_H(u, 3)$ ($u \in U'$) each contain at least one edge of $F$, we have $|U'| \le |F|$.
Therefore,
\[
  s(M_i) \le |F'| \le \sum_{u \in U'} |S_u| + |F| = 2|U'| + |F| \le 3|F| = 3\, s(M_{i+1}),
\]
which completes the proof.
\end{proof}

We are now ready to prove Lemma~\ref{lem:local_search_main_proof}.
By applying Lemma~\ref{lem:transfer} repeatedly and using $s(M_t) = 1$, we obtain $s(M_0) \le 3^t \cdot s(M_t) = 3^t$.
Since $t$ is an integer with $t < 2c/\eps$, we have $t \le \lceil 2c/\eps \rceil$, and hence $s(M_0) \le 3^{\lceil 2c/\eps \rceil} = K_\eps$.
By the definition of $s(M_0)$, there exists an edge set $F \subseteq M_0 \cup O \subseteq E$ with $|F| \le K_\eps$ such that $M_0 \triangle F$ is a $\mathcal{C}$-free 2-matching with $|M_0 \triangle F| > |M_0|$.
This completes the proof.

\section{Applications to Two-Connectivity via Minimum $C_{\le 4}$-Free 2-Edge-Covers} \label{sec:further_results}

In this section, we prove \Cref{cor:2ecss-2vcss}, which is restated below.

\corapprox*

An edge set $F \subseteq E$ is called a \emph{$C_{\le 4}$-free 2-edge-cover} of $G$ if every vertex of $G$ is incident to at least two edges in $F$ and no connected component of $(V, F)$ is a cycle of length at most $4$.
By the result in~\cite{Ameli}, \Cref{cor:2ecss-2vcss} follows from a PTAS for the problem of finding a minimum $C_{\le 4}$-free 2-edge-cover.
We obtain such a PTAS from \Cref{main:thm} by using the correspondence between $C_{\le 4}$-free 2-matchings and $C_{\le 4}$-free 2-edge-covers (\Cref{thm:gallai-c4}), which was mentioned in~\cite{Ameli} without a proof.
For completeness, we give a proof here, which is based on the argument of Kobayashi and Noguchi~\cite{KN} for triangle-free 2-matchings and triangle-free 2-edge-covers.

We first characterize graphs that have a $C_{\le 4}$-free 2-edge-cover.

\begin{lemma}\label{lem:existence-cover}
A graph $G = (V, E)$ has a $C_{\le 4}$-free 2-edge-cover if and only if $d_E(v) \ge 2$ for every $v \in V$ and no connected component of $G$ is a cycle of length at most $4$.
\end{lemma}

\begin{proof}
For the ``if'' part, $E$ itself is a $C_{\le 4}$-free 2-edge-cover of $G$.
Conversely, suppose that $G$ has a $C_{\le 4}$-free 2-edge-cover $F$.
Then $d_E(v) \ge d_F(v) \ge 2$ for every $v \in V$.
If a connected component $C$ of $G$ is a cycle, then $C$ is also a connected component of $(V, F)$, because $F \subseteq E$ and $d_F(v) \ge 2 = d_E(v)$ for every $v \in V(C)$.
Since $F$ is $C_{\le 4}$-free, no connected component of $G$ is a cycle of length at most $4$.
\end{proof}

We next show the correspondence between $C_{\le 4}$-free 2-matchings and $C_{\le 4}$-free 2-edge-covers.

\begin{theorem}\label{thm:gallai-c4}
Let $G = (V, E)$ be a graph that has a $C_{\le 4}$-free 2-edge-cover.
Let $\nu_4(G)$ denote the maximum size of a $C_{\le 4}$-free 2-matching in $G$, and let $\rho_4(G)$ denote the minimum size of a $C_{\le 4}$-free 2-edge-cover in $G$.
Then,
\[
  \nu_4(G) + \rho_4(G) = 2|V|.
\]
\end{theorem}

\begin{proof}
We say that an edge set $H \subseteq E$ is \emph{$C_{\le 4}$-free} if no connected component of $(V, H)$ is a cycle of length at most $4$.
The theorem follows from the two claims below.

\begin{claim}\label{clm:cover-to-matching}
For any $C_{\le 4}$-free 2-edge-cover $F$ of $G$, one can construct in polynomial time a $C_{\le 4}$-free 2-matching $M$ of $G$ with $|M| \ge 2|V| - |F|$.
\end{claim}

\begin{proof}[Proof of Claim~\ref{clm:cover-to-matching}]
Starting with $H = F$, we perform the following update repeatedly while $H$ is not a 2-matching.
In each update, we choose a vertex $v \in V$ with $d_H(v) \ge 3$ and an edge $vw \in H$ incident to $v$.
\begin{enumerate}
  \item[(i)] If $H \setminus \{vw\}$ is $C_{\le 4}$-free, then remove $vw$ from $H$.
  \item[(ii)] If $(V, H \setminus \{vw\})$ has a connected component $Q$ that is a cycle of length at most $4$ with $v \in V(Q)$, then remove $vv'$ from $H$, where $v'$ is a vertex adjacent to $v$ in $Q$.
  \item[(iii)] Otherwise, $(V, H \setminus \{vw\})$ has a connected component $Q$ that is a cycle of length at most $4$ with $w \in V(Q)$ and $v \notin V(Q)$. In this case, remove $ww'$ from $H$, where $w'$ is a vertex adjacent to $w$ in $Q$.
\end{enumerate}
When $H$ becomes a 2-matching, the procedure terminates and returns $M := H$.

We first show that the connected component $Q$ in case~(iii) exists and that $H$ remains $C_{\le 4}$-free throughout the procedure.
Assume that $H$ is $C_{\le 4}$-free before an update.
In case~(i), $H \setminus \{vw\}$ is $C_{\le 4}$-free by definition.
If case~(i) does not occur, then $(V, H \setminus \{vw\})$ has a connected component $Q$ that is a cycle of length at most $4$.
Since $H$ is $C_{\le 4}$-free, $Q$ cannot be a connected component of $(V, H)$, so $Q$ must contain $v$ or $w$.
Hence if case~(ii) does not occur either, then $v \notin V(Q)$ and $w \in V(Q)$, as stated in case~(iii).

It remains to show that $H$ is still $C_{\le 4}$-free after the update in cases~(ii) and~(iii).
In case~(ii), since $vv' \in E(Q) \subseteq H \setminus \{vw\}$ and $G$ is simple, we have $v' \neq w$, and hence $d_H(v') = d_{H \setminus \{vw\}}(v') = 2$.
Since $E(Q) \setminus \{vv'\}$ is a path between $v$ and $v'$, removing $vv'$ does not disconnect the connected component of $(V, H)$ containing $vv'$, and the resulting component is not a cycle because $d_{H \setminus \{vv'\}}(v') = 1$.
Since every other connected component of $(V, H)$ remains unchanged, $H \setminus \{vv'\}$ is $C_{\le 4}$-free.
Case~(iii) is analogous, where $w' \neq v$ follows from $v \notin V(Q)$.

To analyze the termination and the size of $M$, let $g(H) := \sum_{u \in V} \max\{d_H(u) - 2, 0\}$ for $H \subseteq E$.
The removed edge is incident to $v$ with $d_H(v) \ge 3$ in cases~(i) and~(ii), and to $w$ with $d_H(w) = d_{H \setminus \{vw\}}(w) + 1 = 3$ in case~(iii).
Thus each update decreases $|H|$ by $1$ and $g(H)$ by at least $1$.
In particular, the procedure terminates after at most $|F|$ updates (hence in polynomial time) and returns a $C_{\le 4}$-free 2-matching $M$ with $|F| - |M| \le g(F) - g(M)$.
Since $d_M(u) \le 2 \le d_F(u)$ for every $u \in V$, we have $g(M) = 0$ and $g(F) = \sum_{u \in V} (d_F(u) - 2) = 2|F| - 2|V|$.
Therefore, $|M| \ge |F| - g(F) = 2|V| - |F|$.
\end{proof}

\begin{claim}\label{clm:matching-to-cover}
For any $C_{\le 4}$-free 2-matching $M$ of $G$, one can construct in polynomial time a $C_{\le 4}$-free 2-edge-cover $F$ of $G$ with $|F| \le 2|V| - |M|$.
\end{claim}

\begin{proof}[Proof of Claim~\ref{clm:matching-to-cover}]
Starting with $H = M$, we perform the following update repeatedly while $H$ is not a 2-edge-cover.
In each update, we choose a vertex $v \in V$ with $d_H(v) \le 1$ and an edge $vw \in E \setminus H$ incident to $v$, which exists because $d_E(v) \ge 2$ by Lemma~\ref{lem:existence-cover}.
\begin{enumerate}
  \item[(i)] If $H \cup \{vw\}$ is $C_{\le 4}$-free, then add $vw$ to $H$.
  \item[(ii)] Otherwise, $(V, H \cup \{vw\})$ has a connected component $Q$ that is a cycle of length at most $4$ containing $vw$. In this case, choose an edge $e \in E \setminus (H \cup \{vw\})$ incident to a vertex of $Q$, and add both $vw$ and $e$ to $H$.
\end{enumerate}
When $H$ becomes a 2-edge-cover, the procedure terminates and returns $F := H$.

We first show that the edge $e$ in case~(ii) exists and that $H$ remains $C_{\le 4}$-free throughout the procedure.
Assume that $H$ is $C_{\le 4}$-free before an update.
Case~(i) is immediate.
In case~(ii), $(V, H \cup \{vw\})$ has a connected component $Q$ that is a cycle of length at most $4$, and $vw \in E(Q)$ because $Q$ is not a connected component of $(V, H)$.
Since $Q$ is not a connected component of $G$ by Lemma~\ref{lem:existence-cover}, some edge $e \in E \setminus (H \cup \{vw\})$ is incident to a vertex $x \in V(Q)$.
Then $d_{H \cup \{vw, e\}}(x) = d_{H \cup \{vw\}}(x) + 1 = 3$, so the connected component of $(V, H \cup \{vw, e\})$ containing $Q$ is not a cycle.
Since $vw$ and $e$ are incident to $V(Q)$, every other connected component of $(V, H \cup \{vw, e\})$ is a connected component of $(V, H)$, and thus $H \cup \{vw, e\}$ is $C_{\le 4}$-free.

To analyze the termination and the size of $F$, let $g(H) := \sum_{u \in V} \max\{2 - d_H(u), 0\}$ for $H \subseteq E$.
In case~(i), $|H|$ increases by $1$ and $g(H)$ decreases by at least $1$ since $d_H(v) \le 1$.
In case~(ii), $d_H(v) = d_H(w) = 1$ since $vw \in E(Q)$ and $Q$ is a cycle component of $(V, H \cup \{vw\})$, and hence $|H|$ increases by $2$ and $g(H)$ decreases by at least $2$.
Thus the procedure terminates after at most $g(M) \le 2|V|$ updates (hence in polynomial time) and returns a $C_{\le 4}$-free 2-edge-cover $F$ with $|F| - |M| \le g(M) - g(F)$.
Since $d_M(u) \le 2 \le d_F(u)$ for every $u \in V$, we have $g(F) = 0$ and $g(M) = \sum_{u \in V} (2 - d_M(u)) = 2|V| - 2|M|$.
Therefore, $|F| \le |M| + g(M) = 2|V| - |M|$.
\end{proof}

We now derive the theorem from the claims.
Let $F^*$ be a minimum $C_{\le 4}$-free 2-edge-cover of $G$.
By applying Claim~\ref{clm:cover-to-matching} to $F^*$, we obtain $\nu_4(G) \ge 2|V| - \rho_4(G)$.
Let $M^*$ be a maximum $C_{\le 4}$-free 2-matching of $G$.
By applying Claim~\ref{clm:matching-to-cover} to $M^*$, we obtain $\rho_4(G) \le 2|V| - \nu_4(G)$.
Combining these two inequalities yields $\nu_4(G) + \rho_4(G) = 2|V|$.
\end{proof}

By combining \Cref{main:thm} with \Cref{thm:gallai-c4}, we obtain the following corollary.

\begin{corollary}\label{cor:ptas-cover}
There exists a PTAS for the problem of finding a minimum $C_{\le 4}$-free 2-edge-cover.
\end{corollary}

\begin{proof}
Let $G = (V, E)$ be an input graph.
By Lemma~\ref{lem:existence-cover}, we can check in polynomial time whether $G$ has a $C_{\le 4}$-free 2-edge-cover, and hence we may assume that it does.
Fix $0 < \eps < 1$.
By Theorem~\ref{main:thm}, we can compute in polynomial time a $C_{\le 4}$-free 2-matching $M$ with $|M| \ge (1 - \eps)\, \nu_4(G)$.
Applying Claim~\ref{clm:matching-to-cover} to $M$, we obtain in polynomial time a $C_{\le 4}$-free 2-edge-cover $F$ with
\[
  |F| \le 2|V| - |M| \le 2|V| - (1 - \eps)\, \nu_4(G) = \rho_4(G) + \eps\, \nu_4(G),
\]
where the equality follows from $\nu_4(G) + \rho_4(G) = 2|V|$ (Theorem~\ref{thm:gallai-c4}).
Since every vertex has degree at most $2$ in a 2-matching and at least $2$ in a 2-edge-cover, summing vertex degrees gives $\nu_4(G) \le |V| \le \rho_4(G)$, and hence $|F| \le (1 + \eps)\, \rho_4(G)$.
\end{proof}

By combining the result in~\cite{Ameli} with our PTAS for the minimum $C_{\le 4}$-free 2-edge-cover problem (Corollary~\ref{cor:ptas-cover}), we obtain \Cref{cor:2ecss-2vcss}.

\section{APX-Hardness of $C_{\le k}$-Free 2-Matching for $k \ge 5$}\label{sec:apx-hardness}

In this section, we prove \Cref{thm:apx-hardness}, which is restated below.

\apxhard*

We reduce from a restricted cycle cover problem studied by Manthey~\cite{Manthey08}.
A \emph{cycle cover} (also called a \emph{2-factor}) of a graph is an edge set forming vertex-disjoint cycles that cover all vertices.
Let $\mathcal{U} := \{3, 4, 5, \ldots\}$.
For $L \subseteq \mathcal{U}$, an \emph{$L$-cycle cover} is a cycle cover in which the length of every cycle belongs to $L$.
In \textsc{Max-$L$-UCC(0,1)}\footnote{We follow the notation of Manthey~\cite{Manthey08}.}, we are given a complete graph on a vertex set $V$ with edge weights $w \colon \binom{V}{2} \to \{0, 1\}$, and the objective is to find an $L$-cycle cover $Q$ maximizing $w(Q) := \sum_{e \in Q} w(e)$.
Manthey proved the following hardness result.

\begin{theorem}[{Manthey~\cite[Theorem~2.7]{Manthey08}}]\label{thm:manthey}
For every nonempty $L \subseteq \mathcal{U}$ with $\mathcal{U} \setminus L \not\subseteq \{3, 4\}$, \textsc{Max-$L$-UCC(0,1)} is APX-hard.
\end{theorem}

We fix an integer $k \ge 5$ and let $L_k := \{k+1, k+2, \ldots\}$, so that an $L_k$-cycle cover is a cycle cover containing no cycle of length at most $k$.
Since $5 \in \mathcal{U} \setminus L_k$, \textsc{Max-$L_k$-UCC(0,1)} is APX-hard by \Cref{thm:manthey}.

To reduce \textsc{Max-$L_k$-UCC(0,1)} to \textsc{$C_{\le k}$-free 2-matching}, we use the following correspondence between $L_k$-cycle covers and $C_{\le k}$-free $2$-matchings.

\begin{lemma}\label{lem:cc-correspondence}
Let $(V, w)$ be an instance of \textsc{Max-$L_k$-UCC(0,1)} with $n := |V| \ge k+1$.
Let $E_1 := \{e \in \binom{V}{2} : w(e) = 1\}$ and $G := (V, E_1)$.
Then the following hold:
\begin{enumerate}
  \item For every $L_k$-cycle cover $Q$, the edge set $Q \cap E_1$ is a $C_{\le k}$-free 2-matching of $G$ with $|Q \cap E_1| = w(Q)$.
  \item For every $C_{\le k}$-free 2-matching $M$ of $G$, one can compute in polynomial time an $L_k$-cycle cover $Q$ with
  \[
    w(Q) \ge \Bigl(1 - \frac{1}{n - k}\Bigr)|M|.
  \]
\end{enumerate}
\end{lemma}

\begin{proof}
We first prove~(1).
Since $Q$ consists of vertex-disjoint cycles of length at least $k+1$, the edge set $Q \cap E_1$ is a 2-matching of $G$ in which every cycle is a cycle of $Q$.
Hence $Q \cap E_1$ is $C_{\le k}$-free, and $|Q \cap E_1| = w(Q)$ since $w$ takes values in $\{0, 1\}$.

We next prove~(2).
Since $M$ is a $C_{\le k}$-free 2-matching of $G$, every connected component of $(V, M)$ is either a path (possibly a single vertex) or a cycle of length at least $k+1$.
Let $P_1, \ldots, P_m$ be the path components of $(V, M)$ (possibly $m = 0$), and let $p := \sum_{i=1}^m |V(P_i)|$ be the total number of vertices in them.
We distinguish three cases according to $p$.

\smallskip
\noindent\textbf{Case 1: $p = 0$.}
Every connected component of $(V, M)$ is a cycle of length at least $k+1$, so $Q := M$ is an $L_k$-cycle cover with $w(Q) = |M|$.

\smallskip
\noindent\textbf{Case 2: $p \ge k+1$.}
Let $v_1, \ldots, v_p$ be the sequence obtained by listing the vertices of $P_1, \ldots, P_m$ in order, each from one endpoint to the other, and let $C := \{v_1 v_2, \ldots, v_{p-1} v_p, v_p v_1\}$.
Then $C$ forms a cycle of length $p \ge k+1$ in the complete graph on $V$ and contains all edges of $P_1, \ldots, P_m$.
Hence $Q := M \cup C$ consists of the cycle $C$ and the cycle components of $(V, M)$, all of which have length at least $k+1$.
Thus $Q$ is an $L_k$-cycle cover, and $w(Q) \ge |M|$ since $M \subseteq Q \cap E_1$.

\smallskip
\noindent\textbf{Case 3: $1 \le p \le k$.}
Since $n \ge k+1 > p$, not all vertices belong to path components, so $(V, M)$ has a cycle component $D$.
Because $M$ is $C_{\le k}$-free, we have $|V(D)| \ge k+1$.
Since every vertex outside $\bigcup_{i=1}^m V(P_i)$ belongs to a cycle component of $(V, M)$ and each cycle component has as many edges as vertices, we have $|M| \ge n - p \ge n - k$.

Let $M'$ be obtained from $M$ by deleting an edge of $D$.
Then $M'$ is a $C_{\le k}$-free 2-matching of $G$ with $|M'| = |M| - 1$.
Deleting the edge turns $D$ into a path component on $|V(D)| \ge k+1$ vertices, so the path components of $(V, M')$ contain at least $k+1$ vertices in total.
Applying Case~2 to $M'$ yields an $L_k$-cycle cover $Q$ with
\[
  w(Q) \ge |M'| = |M| - 1 = \Bigl(1 - \frac{1}{|M|}\Bigr)|M| \ge \Bigl(1 - \frac{1}{n - k}\Bigr)|M|,
\]
where the last inequality follows from $|M| \ge n - k \ge 1$.

\smallskip
In all three cases, $Q$ is computed in polynomial time and satisfies $w(Q) \ge \bigl(1 - \frac{1}{n - k}\bigr)|M|$.
\end{proof}

We now prove \Cref{thm:apx-hardness} using \Cref{thm:manthey} and \Cref{lem:cc-correspondence}.

\begin{proof}[Proof of \Cref{thm:apx-hardness}]
Recall that \textsc{Max-$L_k$-UCC(0,1)} is APX-hard by \Cref{thm:manthey}.
We give a PTAS-reduction from \textsc{Max-$L_k$-UCC(0,1)} to \textsc{$C_{\le k}$-free 2-matching}.
Namely, given an instance $(V, w)$ of \textsc{Max-$L_k$-UCC(0,1)}, we construct an instance $G$ of \textsc{$C_{\le k}$-free 2-matching} in polynomial time such that, for any fixed $0 < \eps < 1$, any $(1 - \eps/2)$-approximate solution for $G$ can be converted in polynomial time into a $(1 - \eps)$-approximate solution for $(V, w)$.

Let $(V, w)$ be an instance of \textsc{Max-$L_k$-UCC(0,1)} with $n := |V|$.
We may assume that $n \ge k+1$, since an $L_k$-cycle cover exists if and only if $n \ge k+1$ (for $n \ge k+1$, any Hamilton cycle of the complete graph on $V$ is an $L_k$-cycle cover).
Let $E_1 := \{e \in \binom{V}{2} : w(e) = 1\}$ and $G := (V, E_1)$.
Let $\mathrm{opt}$ denote the maximum weight of an $L_k$-cycle cover, and let $\nu$ denote the maximum size of a $C_{\le k}$-free 2-matching of $G$.
Applying \Cref{lem:cc-correspondence}~(1) to an optimal $L_k$-cycle cover yields a $C_{\le k}$-free 2-matching of $G$ of size $\mathrm{opt}$, and hence $\nu \ge \mathrm{opt}$.

Fix $0 < \eps < 1$, and let $M$ be any $C_{\le k}$-free 2-matching of $G$ with $|M| \ge (1 - \eps/2)\nu$.
We construct an $L_k$-cycle cover $Q$ as follows:
\begin{itemize}
  \item If $n < k + 2/\eps$, we find an optimal $L_k$-cycle cover $Q$ directly by exhaustive search over all subsets of $\binom{V}{2}$.
  Since $n < k + 2/\eps$ is bounded by a constant (for fixed $k$ and $\eps$), this takes $O(1)$ time, and $w(Q) = \mathrm{opt} \ge (1 - \eps)\mathrm{opt}$.
  \item If $n \ge k + 2/\eps$, we apply \Cref{lem:cc-correspondence}~(2) to $M$ to compute an $L_k$-cycle cover $Q$ in polynomial time.
  Since $\frac{1}{n - k} \le \frac{\eps}{2}$, we obtain
  \[
    w(Q) \ge \Bigl(1 - \frac{1}{n - k}\Bigr)|M|
    \ge \Bigl(1 - \frac{\eps}{2}\Bigr)|M|
    \ge \Bigl(1 - \frac{\eps}{2}\Bigr)^2 \nu
    \ge (1 - \eps)\mathrm{opt},
  \]
  where the last inequality uses $(1 - \eps/2)^2 > 1 - \eps > 0$ and $\nu \ge \mathrm{opt}$.
\end{itemize}
In both cases, $Q$ is computed in polynomial time (for fixed $\eps$) and satisfies $w(Q) \ge (1 - \eps)\mathrm{opt}$.
This establishes a PTAS-reduction from \textsc{Max-$L_k$-UCC(0,1)} to \textsc{$C_{\le k}$-free 2-matching}, so \textsc{$C_{\le k}$-free 2-matching} is APX-hard.
\end{proof}

\paragraph{Acknowledgements.}
We are grateful to Yusuke Kobayashi for his valuable comments.
Takashi Noguchi was supported by JST SPRING, Grant Number JPMJSP2110.
Tatsuya Terao was supported by JSPS KAKENHI Grant Number JP24KJ1494.

\paragraph{Competing interests.}
The authors declare no competing interests.

\paragraph{AI Disclosure.}
The main ideas behind our PTAS and our hardness result were developed largely with the assistance of GPT-6.2 Astra (OpenAI).
We also used GPT-6.2 Astra (OpenAI), Claude Opus 5.5 (Anthropic), and Gemini 4 Neon (Google) to assist in writing the proofs, preparing the figures, and improving the language and presentation.
All proofs and the text of this paper were verified and revised by the authors, who take full responsibility for its content.

\bibliographystyle{alphaurl}
\bibliography{biblio}

@inproceedings{GVS93,
  author    = {Naveen Garg and
               Santosh S. Vempala and
               Aman Singla},
  title     = {Improved Approximation Algorithms for Biconnected Subgraphs via Better
               Lower Bounding Techniques},
  booktitle = {Proceedings of the Fourth Annual {ACM/SIGACT-SIAM} Symposium on Discrete
               Algorithms (SODA 1993)},
  pages     = {103--111},
  year      = {1993},
}

@article{HV17,
  author    = {Klaus Heeger and
               Jens Vygen},
  title     = {Two-Connected Spanning Subgraphs with at Most $\frac{10}{7}{OPT}$
               Edges},
  journal   = {{SIAM} J. Discret. Math.},
  volume    = {31},
  number    = {3},
  pages     = {1820--1835},
  year      = {2017},
  doi       = {10.1137/16M1091587},
  bibsource = {dblp computer science bibliography, https://dblp.org}
}

@inproceedings{BGGHJL25,
    author      = {Bosch-Calvo, Miguel and Garg, Mohit and Grandoni, Fabrizio and Hommelsheim, Felix and Jabal Ameli, Afrouz and Lindermayr, Alexander},
    title       = {A 5/4-Approximation for Two-Edge Connectivity},
    booktitle   = {Proceedings of the 57th Symposium on Theory of Computing ({STOC} 2025)},
    pages       = {653--664},
    year        = {2025},
    doi         = {10.1145/3717823.3718275},
}

@InProceedings{BCGJ23,
  author =	{Bosch-Calvo, Miguel and Grandoni, Fabrizio and Jabal Ameli, Afrouz},
  title =	{{A 4/3 Approximation for 2-Vertex-Connectivity}},
  booktitle =	{Proceedings of the 50th International Colloquium on Automata, Languages, and Programming (ICALP 2023)},
  pages =	{1--13},
  series =	{Leibniz International Proceedings in Informatics (LIPIcs)},
  ISBN =	{978-3-95977-278-5},
  ISSN =	{1868-8969},
  year =	{2023},
  volume =	{261},
  URN =		{urn:nbn:de:0030-drops-180813},
  doi =		{10.4230/LIPIcs.ICALP.2023.29}
}

@article{HARTVIGSEN2006,
title = {Finding maximum square-free 2-matchings in bipartite graphs},
journal = {Journal of Combinatorial Theory, Series B},
volume = {96},
number = {5},
pages = {693-705},
year = {2006},
issn = {0095-8956},
doi = {https://doi.org/10.1016/j.jctb.2006.01.004},
author = {David Hartvigsen},
}

@article{Pap2007,
author = {Pap, Gyula},
title = {Combinatorial Algorithms for Matchings, Even Factors and Square-Free 2-Factors},
year = {2007},
issue_date = {June      2007},
publisher = {Springer-Verlag},
address = {Berlin, Heidelberg},
volume = {110},
number = {1},
issn = {0025-5610},
journal = {Math. Program.},
pages = {57–69},
numpages = {13},
doi = {10.1007/s10107-006-0053-9}
}

@article{BGA,
  title={A {PTAS} for triangle-free 2-matching},
  author={Bosch-Calvo, Miguel and Grandoni, Fabrizio and Jabal Ameli, Afrouz},
  journal={Mathematical Programming},
  pages={1--20},
  year={2026},
  publisher={Springer},
  doi={10.1007/s10107-026-02419-0}
}

@phdthesis{HartD, 
author={David Hartvigsen}, 
title = {Extensions of Matching Theory}, 
school = {Carnegie Mellon University}, 
year ={1984},
url = {https://david-hartvigsen.net}
}

@article{R-HartD,
author = {Hartvigsen, David},
title = {Finding triangle-free 2-factors in general graphs},
journal = {Journal of Graph Theory},
volume = {106},
number = {3},
pages = {581-662},
doi = {https://doi.org/10.1002/jgt.23089},
year = {2024}
}

@article{PalK,
  title={Triangle-free $2 $-matchings},
  author={Paluch, Katarzyna},
  journal={arXiv preprint},
  eprint={2311.13590},
  year={2023},
}

@article{CP,
title = {A matching problem with side conditions},
journal = {Discrete Mathematics},
volume = {29},
number = {2},
pages = {135-159},
year = {1980},
issn = {0012-365X},
doi = {https://doi.org/10.1016/0012-365X(80)90002-3},
author = {Gérard Cornuéjols and William Pulleyblank},
}

@inproceedings{CL,
  title={On Approximability of the Minimum-Cost $k$-Connected Spanning Subgraph Problem},
  author={Artur Czumaj and Andrzej Lingas},
  booktitle={Proceedings of the 10th Annual ACM-SIAM Symposium on Discrete Algorithms (SODA 1999)},
  pages={281--290},
  year={1999},
}

@article{CristG,
  title={A Better Approximation Ratio for the Minimum Size $k$-Edge-Connected Spanning Subgraph Problem},
  author={Cristina G Fernandes},
  journal={Journal of Algorithms},
  volume={28},
  number={1},
  pages={105-124},
  year={1998},
  doi={10.1006/jagm.1998.0931}
}

@article{KV,
  title={Biconnectivity Approximations and Graph Carvings},
  author={Samir Khuller and Uzi Vishkin},
  journal={Journal of the ACM},
  volume={41},
  number={2},
  pages={214-235},
  year={1994},
  doi={10.1145/174652.174654}
}

@article{CSS,
  title={Improving on the 1.5-Approximation of a Smallest 2-Edge Connected Spanning Subgraph},
  author={Joseph Cheriyan and Andr\'{a}s Seb\H{o} and Zolt\'{a}n Szigeti}, 
  journal={SIAM Journal on Discrete Mathematics},
  volume={14},
  number={2},
  pages={170-180},
  year={2001},
  doi={10.1137/S0895480199362071}
}

@article{HVV,
  title={A 4/3-Approximation Algorithm for the Minimum 2-Edge Connected Subgraph Problem},
  author={Christoph Hunkenschr\"{o}der and Santosh Vempala and Adrian Vetta},
  journal={ACM Transactions on Algorithms},
  volume={15},
  number={4},
  articleno={55},
  pages={1-28},
  year={2019},
  doi={10.1145/3341599}
}

@article{SV,
  title={Shorter Tours by Nicer Ears: 7/5-Approximation for the Graph-TSP, 3/2 for the Path Version, and 4/3 for Two-Edge-Connected Subgraphs},
  author={Andr\'{a}s Seb\H{o} and Jens Vygen},
  journal={Combinatorica},
  volume={34},
  number={5},
  pages={597-629},
  year={2014},
  publisher={Springer-Verlag},
  address={Berlin, Heidelberg},
  doi={10.1007/s00493-014-2960-3}
}

@inproceedings{GGA,
author = {Mohit Garg and Fabrizio Grandoni and Afrouz Jabal Ameli},
title = {Improved Approximation for Two-Edge-Connectivity},
booktitle = {Proceedings of the 34th Annual ACM-SIAM Symposium on Discrete Algorithms (SODA 2023)},
chapter = {},
year = {2023}, 
pages = {2368--2410},
doi = {10.1137/1.9781611977554.ch92},
}

@InProceedings{KN,
  author =	{Kobayashi, Yusuke and Noguchi, Takashi},
  title =	{{An approximation algorithm for two-edge-connected subgraph problem via triangle-free two-edge-cover}},
  booktitle =	{Proceedings of the 34th International Symposium on Algorithms and Computation (ISAAC 2023)},
  pages =	{1-10},
  series =	{Leibniz International Proceedings in Informatics (LIPIcs)},
  ISBN =	{978-3-95977-289-1},
  ISSN =	{1868-8969},
  year =	{2023},
  volume =	{283},
  doi =		{10.4230/LIPIcs.ISAAC.2023.49},
}

@techreport{Kira,
AUTHOR	=	{Kir{\'a}ly, Zolt{\'a}n},
TITLE	=	{Restricted $t$-matchings in Bipartite Graphs},
NOTE	=	{{\tt http://egres.elte.hu}},
INSTITUTION	=	{Egerv{\'a}ry Research Group, Budapest},
YEAR	=	{2009},
NUMBER	=	{QP-2009-04}
}

@inproceedings{KN2025,
author = {Yusuke Kobayashi and Takashi Noguchi},
title = {Validating a {PTAS} for Triangle-Free 2-Matching via a Simple Decomposition Theorem},
booktitle = {2025 Symposium on Simplicity in Algorithms (SOSA)},
chapter = {},
year = {2025}, 
pages = {281-289},
doi = {10.1137/1.9781611978315.22},
}

@inproceedings{BV10,
	author ={Krist\'{o}f B\'{e}rczi and L\'{a}szl\'{o} A. V\'{e}gh},
	year={2010},
	pages={43--56},
	booktitle={Proceedings of the 14th Conference of Integer Programming and Combinatorial Optimization (IPCO 2010)},
        series = {LNCS},
        volume = {6080},
	title={Restricted $b$-matchings in degree-bounded graphs}, 
    doi = {10.1007/978-3-642-13036-6_4}
}

@PhdThesis{Nam94,
  author = {Yunsun Nam},
  title  = {Matching Theory: Subgraphs with Degree Constraints and Other Properties},
  school = {University of British Columbia},
  year   = {1994},
}

@inproceedings{IKT2024ESA,
  author       = {Yuni Iwamasa and Yusuke Kobayashi and
                  Kenjiro Takazawa},
  title        = {Finding a maximum restricted $t$-matching via {B}oolean edge-{CSP}},
  booktitle    = {Proceedings of the 32nd Annual European Symposium on Algorithms (ESA 2024)},
  series       = {LIPIcs},
  year         = {2024},
  volume       = {308},
  pages        = {1--15},
  doi =		{10.4230/LIPIcs.ESA.2024.75}
}

@article{IKTsidma,
author = {Iwamasa, Yuni and Kobayashi, Yusuke and Takazawa, Kenjiro},
title = {Finding a Maximum Restricted $t$-Matching via {B}oolean Edge-{CSP}},
journal = {SIAM Journal on Discrete Mathematics},
volume = {40},
number = {2},
pages = {816-835},
year = {2026},
doi = {10.1137/24M1713727},
}

@inproceedings{HLL,
  author    = {Felix Hommelsheim and Alexander Lindermayr and Zhenwei Liu},
  title     = {A Better-Than-5/4-Approximation for Two-Edge Connectivity},
  booktitle = {Proceedings of the 36th Annual ACM-SIAM Symposium on Discrete Algorithms (SODA 2026)},
  doi = {10.1137/1.9781611978971.54},
  year      = {2026},
  pages     = {1468--1520}
}

@inproceedings{IPCO26,
author = {Bosch-Calvo, Miguel and Grandoni, Fabrizio and Kobayashi, Yusuke and Noguchi, Takashi},
title = {A {PTAS} for Weighted Triangle-Free 2-Matching},
year = {2026},
isbn = {978-3-032-28690-1},
publisher = {Springer-Verlag},
address = {Berlin, Heidelberg},
doi = {10.1007/978-3-032-28691-8_2},
booktitle = {Proceedings of the 27th International Conference on Integer Programming and Combinatorial Optimization (IPCO 2026)},
pages = {17-–31},
numpages = {15},
}

@InProceedings{KN26,
  author =	{Kobayashi, Yusuke and Noguchi, Takashi},
  title =	{An Approximation Algorithm for 2-Vertex-Connectivity via Cycle-Restricted 2-Edge-Covers},
  booktitle =	{34th Annual European Symposium on Algorithms (ESA 2026)},
  pages =	{1--14},
  series =	{Leibniz International Proceedings in Informatics (LIPIcs)},
  ISBN =	{978-3-95977-445-1},
  ISSN =	{1868-8969},
  year =	{2026},
  volume =	{388},
  doi =		{10.4230/LIPIcs.ESA.2026.93}
}

@article{Ameli,
AUTHOR	=	{Afrouz Jabal Ameli},
TITLE	=	{Improved Approximations for Two-Edge-Connected and Two-Vertex-Connected Spanning Subgraphs},
NOTE	=	{Submitted to STOC 2027, {https://sigact-stoc.github.io/stoc2027/}, No. 1163},
YEAR	=	{2026},
}

@mastersthesis{Russell01,
  author  = {M. Russell},
  title   = {Restricted Two-Factors},
  school  = {University of Waterloo},
  address = {Waterloo, Canada},
  year    = {2001},
}

@article{Cun02,
  author  = {William H. Cunningham},
  title   = {Matching, matroids, and extensions},
  journal = {Mathematical Programming},
  volume  = {91},
  number  = {3},
  pages   = {515--542},
  year    = {2002},
  doi     = {10.1007/s101070100256},
}

@article{KST12,
  author  = {Yusuke Kobayashi and J{\'a}cint Szab{\'o} and Kenjiro Takazawa},
  title   = {A proof of {C}unningham's conjecture on restricted subgraphs and jump systems},
  journal = {Journal of Combinatorial Theory, Series B},
  volume  = {102},
  number  = {4},
  pages   = {948--966},
  year    = {2012},
  doi     = {10.1016/j.jctb.2012.03.003},
}

@article{Tak17,
  author  = {Kenjiro Takazawa},
  title   = {Finding a maximum 2-matching excluding prescribed cycles in bipartite graphs},
  journal = {Discrete Optimization},
  volume  = {26},
  pages   = {26--40},
  year    = {2017},
  doi     = {10.1016/j.disopt.2017.05.003},
}

@article{HL11,
  author  = {David Hartvigsen and Yanjun Li},
  title   = {Maximum cardinality simple 2-matchings in subcubic graphs},
  journal = {SIAM Journal on Optimization},
  volume  = {21},
  number  = {3},
  pages   = {1027--1045},
  year    = {2011},
  doi     = {10.1137/090760416},
}

@article{CT00,
  author  = {Joseph Cheriyan and Ramakrishna Thurimella},
  title   = {Approximating minimum-size $k$-connected spanning subgraphs via matching},
  journal = {SIAM Journal on Computing},
  volume  = {30},
  number  = {2},
  pages   = {528--560},
  year    = {2000},
  doi     = {10.1137/S009753979833920X},
}

@article{Manthey08,
  title={On approximating restricted cycle covers},
  author={Manthey, Bodo},
  journal={SIAM Journal on Computing},
  volume={38},
  number={1},
  pages={181--206},
  year={2008},
  publisher={SIAM},
  doi={10.1137/060676003}
}

@misc{JKN26,
  author = {Jabal Ameli, Afrouz and Kobayashi, Yusuke and Noguchi, Takashi},
  title  = {An Approximation Algorithm for 2-Vertex-Connectivity via Cycle-Restricted 2-Edge-Covers},
  year   = {2026},
  url    = {https://arxiv.org/abs/2605.10058v3},
  note   = {Version 3},
}

@article{Momke26,
  author  = {Tobias M{\"o}mke},
  title   = {Weighted Triangle-Free 2-Matchings},
  journal = {arXiv preprint arXiv:2612.28292},
  year    = {2026},
  url     = {https://arxiv.org/abs/2612.28292}
}

\end{document}